\documentclass[10pt,twocolumn]{article}
\usepackage[a4paper,left=1.8cm,right=1.8cm,top=2.3cm,bottom=2.6cm,columnsep=0.7cm]{geometry}
\usepackage[T1]{fontenc}
\usepackage{microtype,booktabs,graphicx,xcolor,amsmath,array,tikz}
\usepackage[hidelinks]{hyperref}
\graphicspath{{fig/}}
\definecolor{cone}{HTML}{1F6FA8}\definecolor{ctwo}{HTML}{2E8B57}
\definecolor{cthree}{HTML}{8A3FA0}\definecolor{cfour}{HTML}{C8423B}
\DeclareRobustCommand{\ph}[1]{\tikz[baseline=(n.base)]\node[circle,fill=\ifcase#1\or cone\or ctwo\or cthree\or cfour\fi,text=white,inner sep=.5pt,font=\bfseries\sffamily\fontsize{6}{6}\selectfont] (n) {#1};}
\newcommand{\spypic}[1]{\raisebox{\dimexpr.3em-.5\height\relax}[0pt][0pt]{\setlength{\fboxsep}{0pt}\setlength{\fboxrule}{.3pt}\fbox{\includegraphics[width=5.2mm]{spy_#1.png}}}}
\newcommand{\iconrow}{\rule[-3mm]{0pt}{6mm}}
\definecolor{newgreen}{HTML}{0B7A33}
\providecommand{\rev}[1]{#1}
\providecommand{\revdel}[1]{}
\newcommand{\newg}[1]{#1}  %
\newcommand{\new}[1]{#1}
\definecolor{chgviolet}{HTML}{A000D0}
\newcommand{\chg}[1]{#1}  %
\newcommand{\mat}[1]{\texttt{\detokenize{#1}}}  %

\usepackage[backend=biber,style=ieee,doi=true,url=true,isbn=false,eprint=false,maxbibnames=6,minbibnames=3]{biblatex}
\AtEveryBibitem{\iffieldundef{doi}{}{\clearfield{url}\clearfield{urlyear}\clearfield{urlmonth}\clearfield{urlday}}}
\DeclareFieldFormat{doi}{DOI:\space\url{https://doi.org/#1}}

\usepackage{etoolbox}
\AtBeginEnvironment{tabular}{\setlength{\tabcolsep}{1.8pt}}
\AtBeginEnvironment{tabular*}{\setlength{\tabcolsep}{1.8pt}}
\usepackage[font=small,labelfont=bf,labelsep=period,skip=4pt]{caption}
\usepackage[explicit]{titlesec}
\titleformat{\section}{\normalfont\large\bfseries}{\thesection}{0.6em}{#1}
\titleformat{\subsection}{\normalfont\normalsize\bfseries}{\thesubsection}{0.6em}{#1}
\titleformat{name=\section,numberless}{\normalfont\large\bfseries}{}{0pt}{#1}
\titlespacing*{\section}{0pt}{1.4ex plus .3ex minus .2ex}{0.8ex plus .1ex}
\titlespacing*{\subsection}{0pt}{1.2ex plus .3ex minus .2ex}{0.5ex plus .1ex}
\usepackage{titling}
\author{%
  Daniel Renschler$^{1,2,\dagger}$, Jonathan Sch\"afer$^{1}$, Jona Schober$^{1}$,
  Adrian Jackson$^{3}$, Johannes Gebert$^{1}$\\[0.6ex]
  {\small $^1$High-Performance Computing Center Stuttgart (HLRS), University of Stuttgart\\
  $^2$Karlsruhe Institute of Technology (KIT) \quad $^3$EPCC, University of Edinburgh}%
}

\newif\ifanonymous\anonymousfalse
\newcommand{\llmwhere}{the Acknowledgments}  %

\newcommand{\paperack}{%
  \section*{Acknowledgments}
  {\footnotesize
  We thank EPCC and the Edinburgh International Data Facility (EIDF) for access to their
  Cerebras CS-3 systems, and Cerebras Systems for confirming the clock frequency.
  The A100 and MI300A measurements ran on the Vulcan and Hunter systems at HLRS;
  the H100 and H200 measurements were run by Adrian Jackson.
  Code and data: \url{https://github.com/hlrs-fcg/cerebras-cg}.
  We used LLMs (Claude Sonnet and Opus 5 to 5.5, GLM 5.3 and 5.4) for writing, for
  checking numbers against the data, and for parts of the code and the analysis.

  }
  \vspace{4pt}
}

\date{}

\begin{document}
\makeatletter
\renewcommand{\thefootnote}{\fnsymbol{footnote}}
\twocolumn[{%
  \begin{center}
    {\LARGE\bfseries FP32 In, 1e-10 Out:\\[0.3ex] Conjugate Gradients on a Wafer$^{*}$\par}
    \vspace{3.2ex}
    {\large \@author\par}
    \vspace{1.8ex}
    \begin{minipage}{0.9\textwidth}
      \small\centering\textbf{Abstract}\\[0.5ex]
      \raggedright\chg{Conjugate gradients (CG) on large sparse matrices is limited by memory bandwidth on GPUs: every iteration streams all matrix entries from off-chip memory. A wafer-scale chip can keep the matrix in on-chip SRAM and skip that trip. We ask when this pays off for a complete solver, FP32 CG inside FP64 iterative refinement run to a true residual of $10^{-10}$. We compare it with an NVIDIA A100, H100 and H200 and an AMD MI300A, each running \rev{the fastest of three vendor-library variants that reach the same residual (including iterative refinement)}, on seven matrices (median of five right-hand sides, setup excluded). On five structural matrices with 29--78 million nonzeros the wafer solves 2.2--4.3 times faster than the A100, 1.2--2.3 times faster than the H200 and 1.5--2.9 times faster than the MI300A. On two matrices with 4--5 million nonzeros it is 0.92 and 1.25 times as fast as the A100, and slower than the H200 (0.51--0.64) and the MI300A (0.70--0.80). The speed has a price: 98--198\,s of setup per matrix plus a compile of about 20 minutes. Counting setup but not the compile, the wafer is ahead of the A100 after 5--117 solves and of the H200 after 14--551 on the large matrices, and never ahead of the MI300A or H200 on the small ones. A wafer therefore pays off for repeated solves with one large matrix, not for one-off solves, and setup is the largest lever we found. We compare Jacobi-scaled CG, not the best solver on each machine.}

    \end{minipage}
  \end{center}
  \vspace{1.2ex}
}]
\makeatother
\footnotetext[1]{Preprint, under review.}
\footnotetext[2]{renschler@hlrs.de}

\section{Introduction}
Conjugate gradients (CG)~\cite{Hestenes1952} is still the standard iterative solver for large sparse
symmetric positive definite systems. On GPUs it is limited by memory bandwidth: each matrix entry is
read once per iteration for a single multiply-add. HPCG, a benchmark built on CG, reaches only a
tiny fraction of the peak arithmetic rate of the machines it ranks~\cite{Dongarra2016}.

The bottleneck is the trip to off-chip memory\rev{ (on a GPU, the HBM, once the matrix exceeds the caches)}, and a wafer-scale chip removes that trip. The
Cerebras System 3 (CS-3), built around one Wafer-Scale Engine 3 (WSE-3) chip, holds its 44\,GB as SRAM spread over roughly 900,000 small processing elements (PEs, a $742\times1113$ grid of them is used here),
with an aggregate memory bandwidth of 21\,PB/s and a two-dimensional mesh between the PEs~\cite{Joshi2026}. If
the matrix fits, every iteration reads it from SRAM next to the arithmetic units, so the memory
limit of the GPU no longer applies. We ask
when this makes a \emph{complete} solver faster than a GPU in practice, and what it costs to get there.

Recent work on the WSE-3 supplies building blocks: SpMV
kernels~\cite{Sun2026,Orihara2026,Renschler2026}, SpMM and SDDMM~\cite{Shah2026}, and a mapping of
unstructured finite elements for the heat equation~\cite{Urquhart2026}. Complete iterative solvers
on the wafer exist for structured grids: BiCGStab on the
Cerebras System 1 (CS-1)~\cite{Rocki2020}, matrix-free CG for
finite volumes on the Cerebras System 2 (CS-2)~\cite{Sai2024}, a geometric multigrid solver that stops at a residual of
$10^{-2}$, the accuracy FP32 allows for its problem~\cite{Joshi2026}, and an FP32 HPCG example in
the vendor's SDK~\cite{CerebrasHPCG}. To our knowledge, none of them solves a general sparse matrix
kept as stored data, reaches a residual far below FP32 accuracy, and accounts for the work off the
wafer.

We build such a solver. FP32 CG runs on one CS-3 at a time, with the matrix resident in PE
memory. Around it, the worker, a CPU beside the wafer, runs FP64 iterative refinement in its usual
form: it computes the true residual in FP64 against the full matrix, hands it to the wafer as the
right-hand side of a new FP32 CG solve, and adds the returned correction to the solution. This
repeats until the true residual is $10^{-10}$. The method is classical; what we measure is its cost
under wafer conditions. We compare the time to solution against
\new{four GPUs, an NVIDIA A100 80\,GB, H100 80\,GB and H200 and an AMD MI300A}, each running \rev{the fastest of three vendor-library variants that
reach the same residual (FP64 CG, FP32 CG inside FP64 refinement, restarted FP64 CG)}, on seven matrices (six from the SuiteSparse collection, one generated).

This paper makes three contributions: (1) a complete solver for stored general sparse matrices on
one wafer, with its capacity and its FP64 accuracy from an FP32 wafer (Sec.~\ref{sec:design}); (2)
time to solution against \new{four} GPUs (Sec.~\ref{sec:tts}) and the full bill of setup, off-wafer work and
break-even (Sec.~\ref{sec:bill}); (3) the anatomy of an iteration and two levers on it
(Sec.~\ref{sec:why}). The study covers one CS-3 at a time, at 750\,MHz, and Jacobi-scaled CG (plain
CG on the two small matrices). It does not look for the best solver on each machine
(Sec.~\ref{sec:limits}).

\section{Related Work}

Work on the wafer falls into three groups: kernels, complete solvers, and the communication and
load-balancing work behind them. Table~\ref{tab:who} lists the works that report a
computation together with its precision, size and comparison.

\begin{table*}[!t]
  \centering
  \footnotesize
  \caption{Related work on the wafer.}
  \label{tab:who}
  \setlength{\tabcolsep}{3pt}
  \begin{tabular*}{\textwidth}{@{\extracolsep{\fill}}p{2.4cm}p{3.1cm}p{2.3cm}p{2.3cm}p{2.5cm}p{1.2cm}p{2.1cm}@{}}
    \toprule
    Work & Operation & Matrix & Precision & Largest size & System & GPU baseline\\
    \midrule
    Sun et al.~\cite{Sun2026} & SpMV, binary (no multiply) & pattern only & none (indices only) &
      5.28G nnz & CS-3 & 4$\times$A100 cuSPARSE\\
    Orihara et al.~\cite{Orihara2026} & SpMV with greedy permutation & stored, general & FP32 & five
      SuiteSparse matrices & CS-3 & none\\
    Renschler et al.~\cite{Renschler2026} & SpMV, arbitrary sparsity, no reordering & general, CSR
      on the host & FP32 & 1,000 nnz per PE (weak scaling) & CS-3 & none\\
    Shah et al.~\cite{Shah2026} & SpMM/SDDMM, host streams the matrix & stored, general & FP32 &
      beats CPU at moderate sparsity & CS-3 & CPU\\
    Urquhart~\cite{Urquhart2026} & unstructured FEM, explicit Euler; CG named as future work &
      matrix-free, unstructured & FP32 & 17.7M DOF & CS-3 & GH200 (MFEM)\\
    Estes et al.~\cite{Estes2026} & allreduce micro-benchmarks & none & none & 512$\times$512 PEs &
      CS-3 & none\\
    Rocki et al.~\cite{Rocki2020} & BiCGStab, 7-point stencil & structured & mixed FP16/32 &
      $600\times595\times1536$ & CS-1 & CPU cluster\\
    Sai et al.~\cite{Sai2024} & CG, finite volume & matrix-free, structured & FP32 &
      $750\times994\times922$ & CS-2 & A100, H100\\
    Joshi et al.~\cite{Joshi2026} (GLOW) & geometric multigrid & structured, constant coefficients &
      FP32, stops at $10^{-2}$ & $512^3$ cells & CS-3 & GH200 (HPGMG)\\
    Cerebras SDK~\cite{CerebrasHPCG} & HPCG example (multigrid CG), 27-point & structured, stored
      coefficients & FP32 & simulator only & simulator & none\\
    \midrule
    \textbf{This work} & CG and fused CG inside refinement & stored, general & FP32 wafer, FP64
      refinement to $10^{-10}$ & 78M nnz to $10^{-10}$; 480M nnz capacity run & CS-3 & A100\new{, H100, H200},
      MI300A\\
    \bottomrule
  \end{tabular*}
\end{table*}

Most kernels are one operation. SpMV has been studied on the WSE-3 for binary matrices up to 5.28
billion nonzeros~\cite{Sun2026}, for load balancing by greedy permutation~\cite{Orihara2026}, and
for arbitrary sparsity patterns without reordering in a poster, which found the transfer
between host and wafer to be the bottleneck~\cite{Renschler2026}; SpMM and SDDMM were measured on
the CS-3~\cite{Shah2026} and SpMM on the WSE-2~\cite{Dobrosavljevic2024}. Beyond sparse algebra,
there are an unstructured finite-element heat-equation code that maps the mesh onto the PE
grid~\cite{Urquhart2026}, a sparse electronic-structure solver~\cite{Polak2026} and a programming
language for spatial dataflow~\cite{Gianinazzi2026}. The finite-element code is the closest in
spirit to ours, but it is explicit and matrix-free and names CG as future work.

Complete iterative solvers exist for structured grids. Rocki et al.~\cite{Rocki2020} run BiCGStab on
a 7-point stencil on the CS-1; they also try mixed FP16/FP32 arithmetic on one momentum system, find
that the residual stops near $10^{-2}$, and name iterative refinement as a possible remedy without
implementing it. Sai et al.~\cite{Sai2024} run matrix-free finite-volume CG on the CS-2, and Joshi
et al.~\cite{Joshi2026} a geometric multigrid solver that stops at $10^{-2}$, the accuracy FP32
allows for their problem. A stencil algorithm for the 3D wave equation~\cite{Jacquelin2022} and the
HPCG example of the vendor's SDK~\cite{CerebrasHPCG} complete the picture; all of them exploit the
regular grid, and none of them reaches a residual far below FP32 accuracy. To our knowledge, no
published solver on the wafer stores a general sparse matrix and reaches a true residual of
$10^{-10}$.

Two lines of work matter for the cost of one iteration. The global sums of CG are allreduce
operations, and on the wafer their design has been studied as a lower bound with near-optimal reduce
schedules~\cite{Luczynski2024}, as a comparison of chain and two-phase designs for iterative
solvers~\cite{Estes2026}, as communication-locality-enhanced bine trees~\cite{DeSensi2025}, and as
tree-based collectives, which reach up to 1.63$\times$ \rev{over fixed-pattern schedules in a cycle-accurate simulator}~\cite{Pasqualoni2026}. An
algebraic breadth-first search on up to $750\times750$ PEs finds
the same limit: its scaling saturates once collectives dominate~\cite{Belli2026}. We use a two-level
allreduce and ask in Sec.~\ref{sec:why} what a better one could buy. For load balance, Orihara et
al.~\cite{Orihara2026} permute rows greedily (3.40$\times$ on Poisson3Da, with communication at
71.2\% of the runtime on F1); we use a random symmetric permutation, which is cheaper and sufficient
to balance the tiles.

On precision, iterative refinement with a low-precision inner solver is
a long-established technique~\cite{Langou2006,Buttari2007,Carson2018,Higham2022}. For the wafer we found only a dense
FP64 GEMM scheme based on bfloat16 slicing~\cite{KattiSastry2026} and no refinement for sparse
solvers. Our contribution is therefore not the method but its measured cost on a wafer, for a stored
general matrix, against GPUs that run FP64 natively. Section~\ref{sec:design} describes the solver.

\section{Solver Design, Capacity and Method}\label{sec:design}

\begin{figure*}[t]
  \centering
  \includegraphics[width=\textwidth]{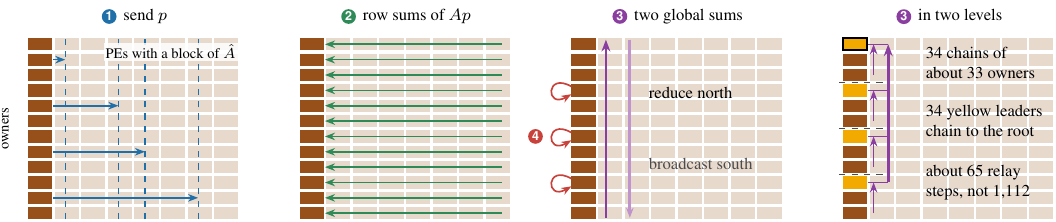}
  \caption{One CG iteration on the $742\times1113$ PE grid (coarse schematic). The 1,113 owners in
    the western column hold the vectors. \ph{1} Each owner sends its piece of $p$ east to one column,
    which multicasts it. \ph{2} Every PE multiplies its tile of the matrix, and the partial row sums
    run west to the owners (the row-sum chain). \ph{3} The two scalar products are summed over the
    owner column by an allreduce; the right panel shows that allreduce in two levels. \ph{4} The owners
    then update their vector pieces. The same numbers mark the pseudocode in Fig.~\ref{fig:algorithm}.}
  \label{fig:wafer-layout}
\end{figure*}

\begin{figure*}[t]
  \centering
  \includegraphics[width=\textwidth]{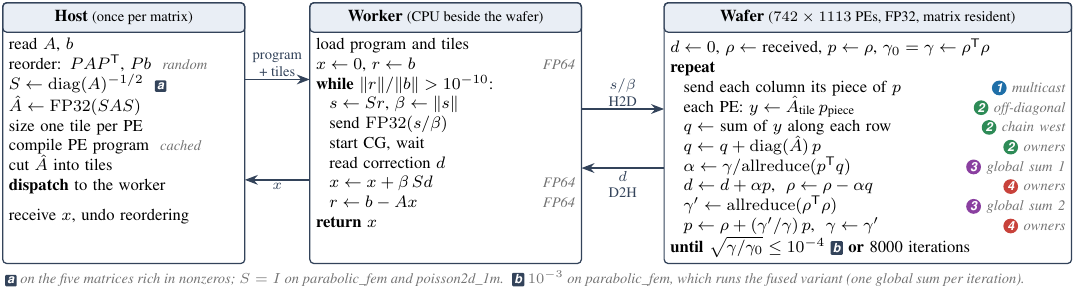}
  \caption{The solver as it runs. The host prepares the matrix once; the worker beside the wafer
    runs the FP64 refinement loop; the wafer runs FP32 CG with the matrix resident. Only vectors
    travel during a solve.}
  \label{fig:algorithm}
\end{figure*}

\begin{table}[!t]
  \centering
  \footnotesize
  \caption{Our seven matrices, sorted by nonzeros.}
  \label{tab:matrices}
  \setlength{\tabcolsep}{3pt}
  \begin{tabular*}{\columnwidth}{@{\extracolsep{\fill}}clrrrl@{}}
    \toprule
    Pattern & Matrix & nonzeros & rows $n$ & $\kappa$ & scaling\\
    \midrule
    \spypic{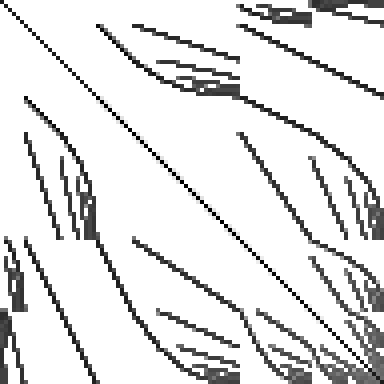} & \iconrow\mat{parabolic_fem} & 3,674,625 & 525,825 & $2.1\times10^{5}$ & none\\
    \spypic{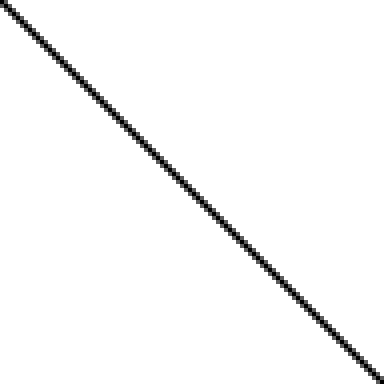} & \iconrow\mat{poisson2d_1m} & 4,996,000 & 1,000,000 & $4.1\times10^{5}$ & none\\
    \spypic{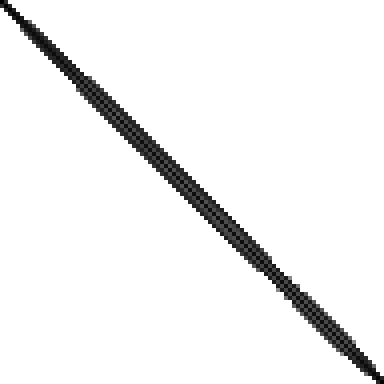} & \iconrow\mat{Fault_639} & 28,614,564 & 638,802 & $6.9\times10^{5}$ & Jacobi\\
    \spypic{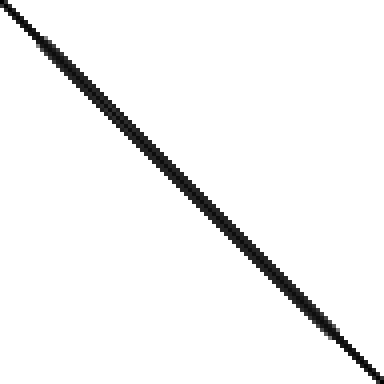} & \iconrow\mat{Emilia_923} & 41,005,206 & 923,136 & $1.8\times10^{6}$ & Jacobi\\
    \spypic{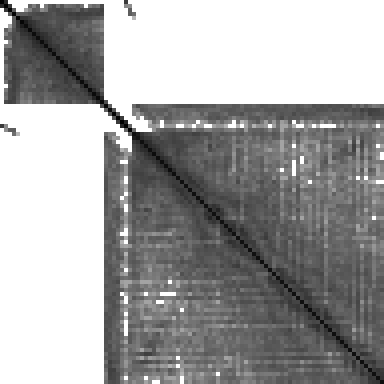} & \iconrow\mat{ldoor} & 46,522,475 & 952,203 & $4.1\times10^{6}$ & Jacobi\\
    \spypic{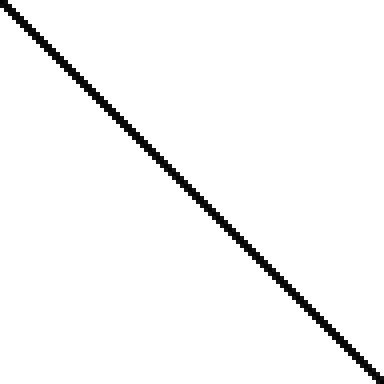} & \iconrow\mat{boneS10} & 55,468,422 & 914,898 & $1.1\times10^{8\,\dagger}$ & Jacobi\\
    \spypic{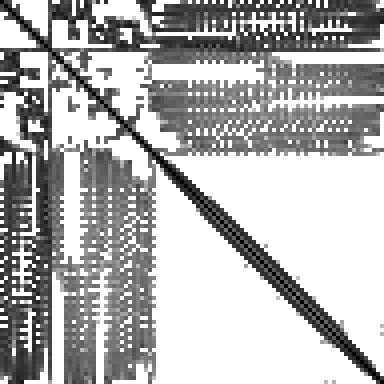} & \iconrow\mat{audikw_1} & 77,651,847 & 943,695 & $1.4\times10^{7\,\dagger}$ & Jacobi\\
    \bottomrule
  \end{tabular*}\par\smallskip
  {\scriptsize $\kappa$: estimated condition number of $D^{-1/2}AD^{-1/2}$ (Sec.~\ref{sec:method}).
  $^\dagger$\,Above $1/\varepsilon_{32}\approx8.4\times10^{6}$. Pattern: nonzeros per cell of a $96\times96$ grid, dark = dense.\par}
\end{table}

The solver keeps the whole matrix in the memory of the wafer's PEs and moves only vectors during a
solve. We use three names for the machines around it. The \emph{host} reads and prepares the
matrix once. The \emph{worker}, a 32-core AMD EPYC 9354P next to the wafer, runs the
FP64 refinement loop and computes the true residual. The \emph{wafer} is a CS-3 system with one
WSE-3 chip; the system's service compiles programs and starts jobs. \chg{We write \emph{wafer} for that system throughout; CS-3 names the same system and WSE-3 only the chip.}

Why this split suits the iteration: on a GPU, \rev{a matrix larger than the caches (40--256\,MB; the five large matrices take 0.35--0.94\,GB in FP64 CSR) is streamed once per iteration
from off-chip memory (the HBM)}, so the traffic sets the iteration time. Here the matrix stays in PE
memory for the whole solve and an iteration moves only vector pieces and two scalars. The
grid matches the decomposition of CG: partial row sums chain along a grid row to the owner of
that row, and the owner column forms the two scalar products. The worker enters only between
inner solves, where it recomputes the residual in FP64 and forms the correction from it; the
matrix itself never travels.

\subsection{Design}

The matrix is spread over a grid of $742\times1113$ PEs, one tile per PE; each PE has
48\,KiB of on-chip memory, and the vectors live on
the 1,113 \emph{owners} in the western column (Fig.~\ref{fig:wafer-layout}). Before tiling, the host
applies a random symmetric permutation, which spreads the nonzeros over the tiles so that the
busiest tile holds 1.3--2.0 times the mean on the five large matrices (4.1--4.2 times on the small
pair); it does not exploit any structure of the matrix. Each nonzero takes 8\,B on the wafer (an
FP32 value and two 16-bit indices), and the diagonal is stored separately. Each owner holds
$K_y\approx n/1113$ entries of every vector. One CG iteration has four phases: \ph{1} the owners send $p$
east to all PEs; \ph{2} every PE multiplies its tile, and the partial row sums travel west through the
PEs of each row to the owner of that row (the \emph{row-sum chain}); \ph{3} two allreduces over
the owner column form the scalar products; and \ph{4} the owners update their vector pieces.

The allreduce has two levels. The owners form 34 segments of up to 33 owners. Within a segment the
running sum passes from owner to owner: the compute engine of each owner receives it, adds its own
value and sends it on. The leaders of the segments repeat this at the second level, and the result
is broadcast back. The owner where the sum ends is the \emph{root owner}. A fused variant of CG~\cite{Chronopoulos1989}
\rev{reorders the recurrences so that both scalar products of an iteration come from one allreduce instead of two.}
It needs $8K_y$\,B plus 1.39\,KB more memory per owner than standard CG; this rule is exact on
\mat{Fault_639} ($K_y=574$, 5,982\,B more in the build reports). Measured, the fused build runs on
\mat{Fault_639} and \mat{parabolic_fem}, and it does not link on the two smallest grids of the scaling study
(Sec.~\ref{sec:why}). \rev{By the same rule the other five matrices would also fit it, with 1.4--3.8\,KB to spare on the worst owner; we did not build them.} The headline runs use fused CG on \mat{parabolic_fem} only;
Section~\ref{sec:tts} gives its effect on one large matrix.

\subsection{FP32 Inside, FP64 Outside}

The wafer computes in FP32, so the solver wraps FP32 CG in FP64 iterative
refinement~\cite{Langou2006,Buttari2007,Carson2018,Higham2022} (Fig.~\ref{fig:algorithm}).\rev{ A GPU may run the same loop entirely on the device, as one of three methods it can choose (Sec.~\ref{sec:method}).} In each
refinement step the worker forms the true residual $r=b-Ax$ in FP64 with the FP64 matrix, the wafer
solves the correction equation $Ad=r$ by FP32 CG, and the worker updates $x$ in FP64. The inner
solve stops when the norm of its recursive residual has fallen by the inner tolerance $\tau$
($\gamma\le\tau^2\gamma_0$ with $\gamma=\rho^T\rho$), with $\tau=10^{-4}$ ($10^{-3}$ on
\mat{parabolic_fem}), or after 8,000 iterations. Refinement stops when the relative true residual
$\lVert b-Ax\rVert/\lVert b\rVert$ is at most $10^{-10}$.

On the five large matrices the host scales the matrix symmetrically, $SAS$ with
$S=\operatorname{diag}(A)^{-1/2}$, before tiling, so that the wafer runs Jacobi-scaled CG without
storing a preconditioner and without PE memory for it. A Jacobi step on the wafer would add about
$8K_y$\,B per owner (6.6--6.8\,KB against 10.6--11.8\,KB free by the same memory report\newg{ on four of the five large matrices; \mat{Fault_639}: 4.6 against 19.5\,KB}); we did
not build it. On the two small matrices all machines run unscaled CG ($S=I$, Table~\ref{tab:matrices}),
because their diagonals are already nearly constant. The diagonal of \mat{poisson2d_1m} is 4 in
every row, and that of \mat{parabolic_fem} is 0.4 in all but 3,072 of its 525,825 rows, where it is
0.1 or 0.2. Scaling by $D^{-1/2}$ would multiply the first matrix by a constant, which leaves CG
unchanged, and would alter the second only in those rows; we did not run a scaled variant.

With a direct inner solver, refinement reaches FP64 accuracy if $\kappa(A)\cdot\varepsilon_{32}<1$,
where $\varepsilon_{32}=2^{-23}$ is the FP32 machine epsilon, i.e.\ for $\kappa$ below about
$8.4\times10^{6}$~\cite{Langou2006}. Our inner solver is CG with an iteration cap, and refinement
still reaches $10^{-10}$ on the two matrices above this bound, \mat{audikw_1} ($\kappa\approx1.4\times
10^{7}$) and \mat{boneS10} ($1.1\times10^{8}$); on \mat{boneS10} every inner solve stops at the cap.
Section~\ref{sec:tts} gives what this accuracy costs.

\subsection{Capacity}\label{sec:capacity}

The wafer holds many nonzeros but few rows. Its limit in nonzeros comes from the busiest tile; its
limit in rows comes from the memory of the owners, which hold the vectors\newg{: one column of 1,113 PEs with 48\,KiB each, 52\,MiB, a 742nd of the SRAM of the grid in use. This is a choice of our implementation, not a limit of the wafer}. With an unchanged CG
kernel, a generated matrix with 480 million nonzeros ran at 58,190 cycles per iteration
(77.6\,\textmu s)\newg{; this matrix is random and well conditioned, so the run shows that it fits and runs, not that such a problem is realistic}. A generated 3D problem with 1.317 million rows was built, uploaded and run,
and the memory per owner extrapolates to a limit of about 1.4 million rows\newg{ in this implementation}. The complete solver ran to $10^{-10}$ up to 78 million nonzeros
(\mat{audikw_1}). Refinement at 480 million nonzeros failed on the worker side: one message exceeded
2\,GiB, a limit of the software beside the wafer, not of the wafer.

\subsection{Measurement Method}\label{sec:method}

\begin{figure}[!t]
  \centering
  \includegraphics[width=\columnwidth]{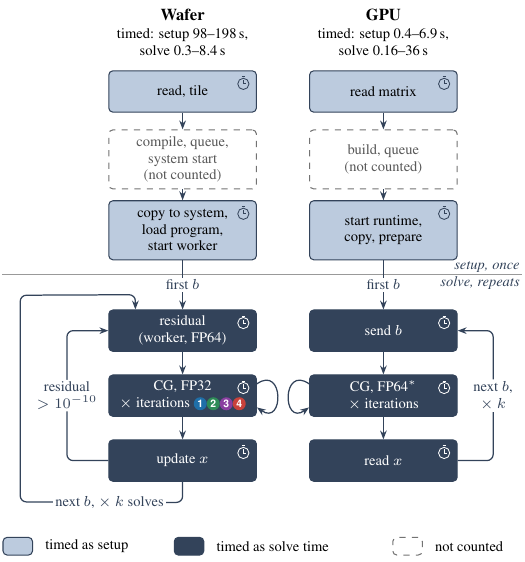}
  \caption{What is timed, for one matrix on each machine. Setup happens once per matrix; the solve
    repeats for every right-hand side ($k$ solves with the same matrix). The stopwatch marks what is
    timed: light blue as setup (Table~\ref{tab:setup}, Fig.~\ref{fig:breakeven}), dark as solve time
    (Fig.~\ref{fig:matrices}). Dashed steps are not counted; their order is only indicative. The wafer
    runs the refinement loop of Fig.~\ref{fig:algorithm}, with the phases \ph{1}--\ph{4} of one CG
    iteration; the times are ranges over the seven matrices. $^{*}$\,\new{The A100 and the MI300A} each run the fastest of FP64 CG,
    FP32 refinement and restarted FP64 CG: FP64 CG or restarted FP64 in 9 of the 14 runs, FP32
    refinement in 5\new{; the H100 and H200 run the A100's choice}.}
  \label{fig:timeline}
\end{figure}

\chg{All seven matrices of the comparison (Table~\ref{tab:matrices}) have at most one million rows: six come from the SuiteSparse Matrix Collection~\cite{Davis2011}, and \mat{poisson2d_1m} is the 5-point Laplacian on a $1000\times1000$ grid, generated by the authors. We chose matrices with many nonzeros under that row limit. The SuiteSparse index (snapshot of October 2023) lists 230 real symmetric positive definite matrices with at most one million rows, and nine of them have 28 million stored entries or more. Five of the nine are in our set; \mat{bone010}, \mat{inline_1} and \mat{nd24k} were screened on the A100 and not followed up. We put the focus on the seven shown.}

We time three things. \emph{Device time} counts wafer cycles. Cycles per iteration are the slope
of the device cycles over runs of 10, 20 and 40 iterations, so that the fixed cost of a launch
drops out, and we convert cycles at 750\,MHz, the clock confirmed by the vendor for the setup we use. \emph{Solve time}
is the wall-clock time of one complete solve on a resident matrix (Fig.~\ref{fig:timeline}): on the wafer it
includes the residual on the worker, the transfers and the start of each refinement step; on a GPU it
includes sending $b$ to the device and reading $x$ back\newg{; the GPU refinement computes its FP64 residual and correction on the device, the wafer's runs on the worker and is part of the wafer's solve time, since the wafer computes in FP32}. Figure~\ref{fig:matrices} reports solve times.
\emph{Setup} is the timed preparation of a new matrix before its first solve; \newg{all machines read the same binary CSR file;} on the wafer, reading
includes the FP64 copy for the worker\rev{; on a GPU, the first-call warm-up of the library is in neither setup nor solve time.
Table~\ref{tab:setup} lists the setup and Fig.~\ref{fig:breakeven} adds it to the solve times.} Compile (once per
shape), queue and the system start are reported separately (Sec.~\ref{sec:bill}). The random permutation and the Jacobi scaling run on the host
between reading and tiling, outside the setup timers but inside the total wall time of a job; with
other host bookkeeping they take at most 6--39\,s per matrix (total wall time minus all timed
phases), an upper bound.

The A100 and the MI300A each run the fastest of three methods that reaches the target: FP64 CG, FP32 CG inside FP64
refinement with inner tolerances from $10^{-1}$ to $10^{-4}$, and restarted FP64 CG with inner
tolerances from $10^{-5}$ to $10^{-10}$; the GPU tolerances are on the residual norm, as on the
wafer. FP64 CG with Jacobi stops on the preconditioned residual $r^TM^{-1}r$, which falls faster
than the true residual; to keep the true residual at the target, we ran it with tolerances as
low as $10^{-16}$. The method and tolerance are chosen on
the first right-hand side and then run on the others.

\chg{The GPUs use the vendor libraries (cuSPARSE and cuBLAS with CUDA 13.5 on an A100 80\,GB SXM4; rocSPARSE and rocBLAS with ROCm 6.4.1 on an MI300A), CSR in the natural ordering, the library's SpMV preprocessing, and a kernel of our own for the vector updates, launched as graphs of 25-iteration chunks. Convergence is checked once per chunk, and the overshoot inside the chunk is included in the time. Each uses the CSR ALG1 algorithm or the default, which differ by at most 0.4\% on the A100 and 2.3\% on the MI300A; ALG2 was 7--13\% slower on the A100 and 5--24\% slower on the MI300A, and switching the preprocessing off cost up to 10\% and 25\%. The library's analysis of the matrix counts as setup; the first-call warm-up of the library is in neither the setup nor the solve time.}

\chg{The H100 80\,GB (HBM3) and the H200 (141\,GB, HBM3e) ran the CUDA 12.8 runtime and the same code. For each matrix they use the method and tolerance that the A100 had chosen, on the same five vectors and with the same timing: FP64 CG on \mat{parabolic_fem}, \mat{poisson2d_1m} and \mat{audikw_1}, FP32 refinement on \mat{Fault_639}, \mat{Emilia_923} and \mat{ldoor}, restarted FP64 CG on \mat{boneS10}. The MI300A chose the same, except on \mat{ldoor} and, with another inner tolerance, on \mat{Emilia_923}. Two complete H100 runs agree to within 0.1\% in the median (0.4\% in a single run). The four GPUs come from two vendors and three architectures, so the comparison is not tied to one vendor's software stack or to one point in time.}

The matrices come without right-hand sides, so we use five pseudo-random vectors with entries in
$[-1,1]$ from fixed seeds, the same on the wafer and on \new{all four GPUs}. Generating one takes about
0.1\,s, which is negligible. A run counts if its final true residual, recomputed in FP64 against
the full matrix, is at most $1.005\times10^{-10}$; the margin covers rounding in the check. We
report the median over the five vectors. One MI300A run on \mat{audikw_1} ended at $1.1\times10^{-10}$
\new{and one H100 run on it at $1.24\times10^{-10}$; both} count\new{} as failed\new{, and those medians are} over four runs (the lower of the two middle values). The wafer time of one vector differs from the median by up to 28\% (\mat{poisson2d_1m};
21\% on \mat{audikw_1}), mostly because the number of refinement steps differs by one. Separate wafer
jobs with the same vector differed by at most 5.3\% \newg{(two or three jobs each, older vectors)}.

The condition numbers in Table~\ref{tab:matrices} are not published for these matrices. We
estimate them from the extreme Ritz values --- the outermost eigenvalue estimates of the
Lanczos tridiagonal --- that FP64 Jacobi-CG builds
as a by-product~\cite{Hestenes1952,Paige1972,Meurant2006,Golub2013}, run to a relative residual of
$10^{-11}$. The estimate approaches $\kappa$ from below; on \mat{boneS10} it changed by less than 1\%
over the last 1,000 of 39,941 iterations. For the two small matrices, which run unscaled, the table
gives $\kappa$ of the scaled matrix; on \mat{poisson2d_1m} the diagonal is constant, so the two agree.

Our use of LLMs is described in \llmwhere.

With the solver and what is timed fixed, Section~\ref{sec:tts} asks how fast it is.

\section{Time to Solution against GPUs}\label{sec:tts}

\begin{figure*}[t]
  \centering
  \includegraphics[width=\textwidth]{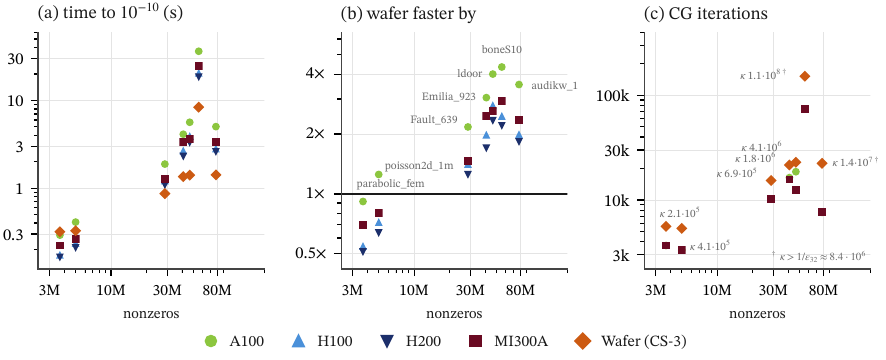}
  \caption{The seven matrices and their results, plotted against their nonzeros; sizes and
    condition numbers are in Table~\ref{tab:matrices}. (a) Solve time in
    seconds to a true residual of $10^{-10}$, setup excluded (median of five right-hand sides;
    MI300A \new{and H100} on \mat{audikw_1}: four; GPUs with the library's SpMV preprocessing; separate wafer jobs with
    the same vector differed by at most 5.3\%\newg{, older vectors, two or three jobs each}). (b) A GPU's time divided by the wafer's; the
    A100 points are labelled. (c) CG iterations of the run shown in (a)\newg{ (wafer: inner iterations, summed over the refinement steps)} \new{(the H100 and H200 are not drawn: they run the A100's methods, within 0.5\% of its iterations)}, with the condition
    number $\kappa$ at each wafer point: the wafer runs FP32 CG inside FP64 refinement
    (\mat{parabolic_fem}: fused CG, inner tolerance $10^{-3}$; the others standard CG at $10^{-4}$),
    the A100 and the MI300A each their fastest method that reaches the target (FP64 CG, FP32 refinement or restarted FP64
    CG). The wafer needs more iterations on every matrix and still wins where nonzeros are many.
    $^\dagger$\,$\kappa$ above $1/\varepsilon_{32}\approx8.4\times10^{6}$ (Sec.~\ref{sec:design}).}
  \label{fig:matrices}
\end{figure*}

On the five large matrices, with 29--78 million nonzeros, the wafer solves 2.2--4.3 times faster
than the A100 and 1.5--2.9 times faster than the MI300A (Fig.~\ref{fig:matrices}b). It does so
although it needs 1.2--2.9 times as many iterations as any GPU (Fig.~\ref{fig:matrices}c): its
FP32 inner solve restarts at each refinement step, its inner tolerance is fixed per matrix and not
tuned, and on \mat{boneS10} each step stops at the iteration cap. It wins because its iterations are
short and grow little with the matrix. The device time per iteration is 45--54\,\textmu s (34k--40k
cycles) on the five large matrices. A GPU's solve time per iteration, whichever method it ran, is
\newg{106}--659\,\textmu s there, against \new{44}--123\,\textmu s on the two small matrices. Most of a wafer
solve is device time, 80--91\% on the five large matrices; the rest is the residual on the
worker, the transfers and the start of each refinement step (Sec.~\ref{sec:bill}).

\chg{On the two small matrices, with 4--5 million nonzeros, the wafer has no clear advantage. We give ratios of a GPU's solve time to the wafer's, so a ratio below 1 means the wafer is slower. Against the A100 the ratio is 0.92 on \mat{parabolic_fem} and 1.25 on \mat{poisson2d_1m}, and} the MI300A is 1.43 and 1.24 times faster than the wafer. Per iteration the wafer
is still ahead: its device time of 33 and 48\,\textmu s per iteration is \new{1.3}--2.6 times shorter
than a GPU's solve time per iteration. But \new{all four} GPUs reach the target with plain FP64 CG, while the
wafer needs 1.5--1.6 times as many iterations, and 41\% (\mat{parabolic_fem}) and 22\% (\mat{poisson2d_1m}) of a
wafer solve lie outside the device; the residual on the worker alone takes 29\% on \mat{parabolic_fem}.
This is what separates the small pair from the large five: the wafer's lead per iteration grows
with the number of nonzeros, because a GPU's iteration time does and the wafer's barely does. On
the two small matrices that lead is too small to cover the extra iterations and the work outside the
device.

\chg{The GPUs may also run these two matrices faster than their memory bandwidth suggests. In FP64 CSR they take 46 and 64\,MB, which fits the MI300A's 256\,MB Infinity Cache and partly the 40--50\,MB L2 of the NVIDIA GPUs (vendor figures); we did not measure this.}

\chg{The lead on \mat{poisson2d_1m} is also within the spread of the wafer. Its solve time varies between vectors by up to 28\% (0.30--0.42\,s, Sec.~\ref{sec:method}), and for single vectors the ratio against the A100 ranges from 0.99 to 1.35. On the five large matrices the ratio never falls below 1.12 for any vector against any GPU (the H200 on \mat{Fault_639}).}

FP64 accuracy from an FP32 wafer costs three things.
First, iterations (above). Second, the worker: the FP64 residual takes 6--29\% of a wafer
solve and the transfers 2--7\%. Third, overshoot: the last refinement step takes 16--29\% of the
inner iterations on four of the five large matrices (5\% on \mat{boneS10}, whose steps all stop at the
cap), and the final true residual lies ten or more times below the target in 13 of the 35 wafer
runs, about a hundred times below it on all five vectors of \mat{Emilia_923} (89--120$\times$). \chg{The GPU refinement and restarted runs overshoot too: they end at $1.0\times10^{-12}$ to $3.3\times10^{-11}$ on \mat{boneS10}, \mat{Emilia_923} (MI300A) and \mat{ldoor} (A100), and elsewhere at $7\times10^{-12}$ to $1.0\times10^{-10}$, closer to the target than the wafer runs.}

The hardest matrix, \mat{boneS10} ($\kappa\approx1.1\times10^{8}$), gives the largest ratios, 4.3 against
the A100 and 2.9 against the MI300A. On \new{the A100 and the MI300A} FP64 CG levels off at a true residual of
$2.8\times10^{-10}$ and does not reach the target. Restarted FP64 CG reaches it in 36.3\,s on the
A100 and 24.5\,s on the MI300A; these are the GPU times in Fig.~\ref{fig:matrices}. On the wafer
the inner solve stops at its cap of 8,000 iterations in every refinement step, and refinement
still converges. A cap of 24,000 iterations made it slower: the first right-hand side took 16.8\,s
instead of 7.5\,s. \newg{This is the best case for the wafer, not a typical one: every inner solve stops at its iteration cap, and the
iteration counts in Fig.~\ref{fig:matrices}c compare the wafer's inner iterations with the GPUs' iterations.}

The MI300A is 1.2--1.6 times faster than the A100 on all seven matrices. Per iteration it is
1.3--1.6 times faster wherever \new{the A100 and the MI300A} ended with the same method (1.5 on \mat{Fault_639}, \mat{audikw_1}
and \mat{boneS10}; 1.3 and 1.6 on the two small matrices). On \mat{ldoor} and \mat{Emilia_923} \new{the A100 and the MI300A} ended
with different methods or tolerances, so their time ratio differs.

\begin{table}[t]
  \centering
  \footnotesize
  \caption{Solve time in seconds to a true residual of $10^{-10}$, setup excluded, median of five right-hand sides \new{(H100 on \mat{audikw_1}: four)}:
    the four GPUs and the wafer. Last column: H200 time divided by wafer time.}
  \label{tab:newer}
  \setlength{\tabcolsep}{3.5pt}
  \begin{tabular}{@{}lrrrrrr@{}}
    \toprule
    Matrix & A100 & H100 & H200 & MI300A & wafer & H200/wafer\\
    \midrule
    \mat{parabolic_fem} & 0.29 & 0.17 & 0.16 & 0.22 & 0.32 & 0.51\\
    \mat{poisson2d_1m} & 0.41 & 0.24 & 0.21 & 0.26 & 0.33 & 0.64\\
    \mat{Fault_639} & 1.88 & 1.23 & 1.08 & 1.27 & 0.87 & 1.25\\
    \mat{Emilia_923} & 4.12 & 2.68 & 2.29 & 3.33 & 1.35 & 1.69\\
    \mat{ldoor} & 5.64 & 3.94 & 3.28 & 3.67 & 1.41 & 2.33\\
    \mat{audikw_1} & 5.03 & 2.83 & 2.58 & 3.34 & 1.42 & 1.82\\
    \mat{boneS10} & 36.35 & 20.65 & 18.38 & 24.46 & 8.37 & 2.20\\
    \bottomrule
  \end{tabular}
\end{table}

\new{Table~\ref{tab:newer} gives the times on all four GPUs. The H200 is 1.7--2.0 times faster
than the A100 and 1.1--1.5 times faster than the MI300A; the H100 is 1.4--1.8 times faster than the A100 and
between 0.9 and 1.3 times as fast as the MI300A. Against the H100 the wafer is 1.4--2.8 times faster on the five large
matrices, against the H200 1.2--2.3 times (1.25 on \mat{Fault_639}, 2.3 on \mat{ldoor}). On the two small matrices it is
slower than both:
0.55 and 0.72 times as fast as the H100,
0.51 and 0.64 times as fast as the H200. The
pattern is the same for all four GPUs (the five large matrices won, the small pair lost, \newg{except \mat{poisson2d_1m} against the A100}), so the explanation above
holds. The wafer's lead on the large matrices is smaller against the faster GPUs, by the factor of 1.7--2.0 that the H200 gains over the A100\new{ (a factor that mixes hardware and software\rev{; the A100 had the newer one: CUDA 13.5, against 12.8 on the H100 and H200})}.}
\newg{Measured triad bandwidth is 1.75\,TB/s on the A100, 3.12 on the H100, 4.17 on the H200 and 3.69 on the MI300A. On \mat{Fault_639}, \mat{audikw_1} and \mat{boneS10} an iteration handles 630--1,440 billion nonzeros per second on the wafer (device time), against 110--160 on the A100, 200--240 on the H100, 220--270 on the H200 and 170--230 on the MI300A (solve time per iteration).}

The comparison favours \newg{the A100 and the MI300A}. \new{Their} methods and tolerances were tuned (Sec.~\ref{sec:method});
the headline wafer runs use one inner tolerance per matrix ($10^{-3}$ with fused CG on
\mat{parabolic_fem}, $10^{-4}$ with standard CG on the others), chosen once and not tuned. Variants on
the same wafer show what tuning would add. A looser tolerance for the last refinement step only, so
that it does not overshoot, makes the five large matrices up to 12\% faster (\mat{Fault_639} $-10$\%,
\mat{Emilia_923} $-12$\%, \mat{ldoor} $-8$\%, \mat{audikw_1} $-3$\%; \mat{boneS10} $-0.5$\%, within the run-to-run
spread, because its tolerance never binds). An inner tolerance of $10^{-3}$ saves 22\% on
\mat{Emilia_923} (one right-hand side). Fused CG on \mat{Fault_639} takes 0.77 instead of 0.87\,s ($-11$\%,
median of five right-hand sides), although it needs 2--5\% more inner iterations; it was measured
only after the headline runs. We keep the untuned numbers as the headline; they probably understate
the wafer.

These are times per solve with the setup excluded; Section~\ref{sec:bill} puts the setup back.

\section{The Full Bill: Setup, Off-Wafer Work and Break-Even}\label{sec:bill}

\begin{figure*}[t]
  \centering
  \includegraphics[width=\textwidth]{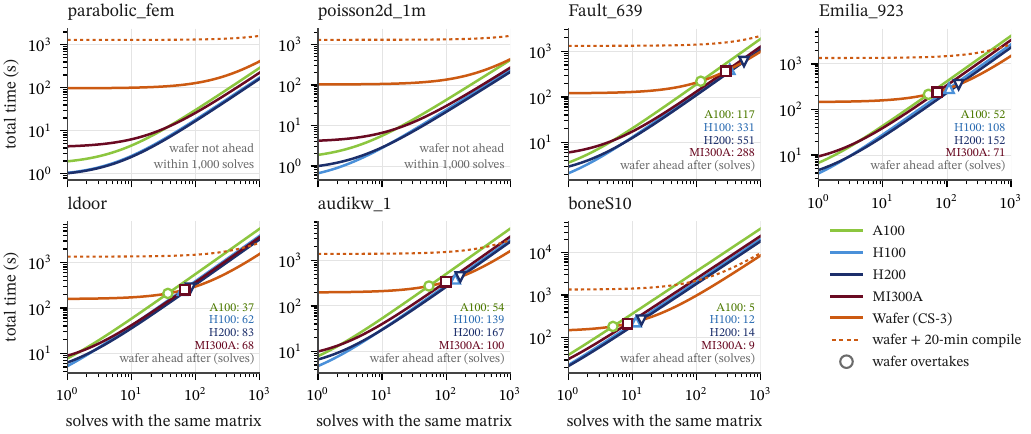}
  \caption{Setup once, then $k$ solves with the same matrix: total time estimated from the measured
    setup and solve times. Wafer setup is reading, tiling, copying and loading; queue waiting, the system
    start, which only the wafer has, and the compile are left out. Open marks, and the numbers in
    each panel: where the wafer overtakes a GPU, in solves\newg{. The dotted line adds a compile of 20 minutes to the wafer's setup}.}
  \label{fig:breakeven}
\end{figure*}

\begin{table*}[t]
  \centering
  \footnotesize
  \caption{Setup per new matrix in seconds, before the first solve, and the break-even number of solves.}
  \label{tab:setup}
  \setlength{\tabcolsep}{4pt}
  \begin{tabular*}{\textwidth}{@{\extracolsep{\fill}}lrrrrrrrrrrrrr@{}}
    \toprule
    & \multicolumn{5}{c}{wafer setup} & \multicolumn{4}{c}{GPU setup}
      & \multicolumn{4}{c}{break-even}\\
    \cmidrule(lr){2-6}\cmidrule(lr){7-10}\cmidrule(l){11-14}
    Matrix & read & tile & copy & load & total & A100 & \new{H100} & \new{H200} & MI300A
      & A100 & \new{H100} & \new{H200} & MI300A\\
    \midrule
    \mat{parabolic_fem} & 9.4 & 8.3 & 1.9 & 78.0 & 98 & 1.7 & \new{0.9} & \new{0.9} & 4.2 & -- & \new{--} & \new{--} & --\\
    \mat{poisson2d_1m} & 1.2 & 9.4 & 3.1 & 88.8 & 103 & 1.5 & \new{0.4} & \new{0.8} & 3.9 & 1,220 & \new{--} & \new{--} & --\\
    \mat{Fault_639} & 5.2 & 25.0 & 8.5 & 81.3 & 120 & 1.7 & \new{0.9} & \new{1.9} & 4.8 & 117 & \new{331} & \new{551} & 288\\
    \mat{Emilia_923} & 7.0 & 34.3 & 15.1 & 88.7 & 145 & 2.7 & \new{1.3} & \new{2.4} & 6.0 & 52 & \new{108} & \new{152} & 71\\
    \mat{ldoor} & 21.3 & 33.4 & 12.1 & 90.7 & 158 & 2.1 & \new{1.3} & \new{3.0} & 5.2 & 37 & \new{62} & \new{83} & 68\\
    \mat{boneS10} & 7.9 & 32.2 & 13.2 & 88.6 & 142 & 3.0 & \new{2.2} & \new{3.2} & 6.9 & 5 & \new{12} & \new{14} & 9\\
    \mat{audikw_1} & 28.6 & 58.7 & 19.9 & 90.6 & 198 & 2.8 & \new{1.9} & \new{4.0} & 6.6 & 54 & \new{139} & \new{167} & 100\\
    \bottomrule
  \end{tabular*}\par\smallskip
  {\scriptsize Values are medians (MI300A \new{and H100} on \mat{audikw_1}: four runs). Break-even: the smallest number
  of solves with the same matrix after which the wafer is ahead in total time; ``--'': never.\par}
\end{table*}

Counting the setup of both machines, the wafer is ahead of the A100 after 5--117 solves on the
five large matrices, \new{of the H100 after 12--331, of the H200 after 14--551} and of the MI300A after 9--288
(Table~\ref{tab:setup}, Fig.~\ref{fig:breakeven}). A matrix that is already resident on the wafer
needs no setup: its solves are faster from the first one on the five large matrices. On the two
small matrices the wafer is never ahead of the MI300A, and against the A100 only on \mat{poisson2d_1m},
after 1,220 solves\new{; against the H100 and the H200 it is never ahead there}. \chg{The break-even is the extra wafer setup divided by the time the wafer saves per solve. It is therefore smallest on \mat{boneS10} (5--14 solves), where the wafer saves most, and largest on \mat{Fault_639} (117--551), where it saves least of the five large matrices. The GPUs' own setup is only 0.4--6.9\,s.} These counts are estimates from
the measured setup and solve times. One case is measured as a sequence: the \mat{boneS10} job on the
wafer is the setup plus five solves with the matrix resident, 141.9\,s and 40.5\,s, together
182.4\,s; the A100 needs 3.0\,s of setup and 180.7\,s for its five solves, together 183.7\,s. The
wafer is ahead at the fifth solve, as computed, but the GPU solves are separate runs.

A compiled wafer program fixes the grid, the number of vector entries per owner $K_y$, the
capacity of the busiest tile and the CG variant; we call these the \emph{shape} of a matrix. Each
of the seven matrices has its own shape and needed its own compile. A program can be reused for a
matrix of the same shape, for example new values on the same sparsity pattern; whether a program
compiled for a larger shape runs a smaller matrix we did not test. A compile of the
$742\times1113$ programs took 16--20 minutes \newg{in the 20 compiles of this size logged with our data} (961--1,205\,s);
none of these is a program of the headline runs, which were loaded from
a cache. Compile time follows the shared service and its queue rather than the solver, so we do not
count it in the break-even. \newg{The dotted line in Fig.~\ref{fig:breakeven} shows its weight: with a compile of 1,200\,s added, the break-even rises to 48--1,299 solves against the A100, 110--3,660 against the H100, 134--6,147 against the H200 and 83--3,281 against the MI300A, on the five large matrices.} A GPU program is built once for all matrices.

Setup is the second cost. A new matrix costs the wafer 98--198\,s before its first solve
(120--198\,s on the five large matrices), against 1.5--3.0\,s on the A100 and 3.9--6.9\,s on the
MI300A. The largest part is loading the program and starting the worker, 78--91\,s on every
matrix. The other parts grow with the matrix: reading it, including the FP64 copy that the worker
keeps for the residual, takes 1--29\,s, splitting it into tiles 8--59\,s, and copying it to the
system 2--20\,s. The random permutation and the Jacobi scaling, which the host applies between
reading and tiling, are not inside these times, but they are inside the wall time of the job. The
wall time minus all timed phases is 6--39\,s per matrix (13\,s on \mat{Fault_639}, 22\,s on \mat{boneS10},
39\,s on \mat{audikw_1}). This is an upper bound, because it also contains hashing, the memory report and
the final residual checks. If it were all added to the wafer setup, the break-even against the A100
would move from 117 to 130 solves on \mat{Fault_639}, from 52 to 59 on \mat{Emilia_923}, from 37 to 45 on
\mat{ldoor}, from 5 to 6 on \mat{boneS10} and from 54 to 65 on \mat{audikw_1} (with the same program).

Two costs are left out of the comparison: waiting in a queue, on both sides, and starting the
system, which only the wafer has. The system start took 30--106\,s in every run in our data;
like the compile, these costs follow the shared service and its queue
rather than the solver, so we do not treat them as benchmark data. A user of the wafer pays them in
addition.

Once the matrix is resident, every wafer solve still pays the worker, the CPU beside the wafer
that runs the FP64 refinement loop: the FP64 residual takes
6--29\% of the solve time (29\% on \mat{parabolic_fem}, 6--12\% on the other six) and the transfers
2--7\%. Both are part of the times in Sec.~\ref{sec:tts}. The transfers stay small because only
vectors travel during a solve.

Section~\ref{sec:why} asks what sets the time per solve and which levers could lower it.

\section{What Sets the Time of an Iteration}\label{sec:why}

\begin{figure}[t]
  \centering
  \includegraphics[width=\columnwidth]{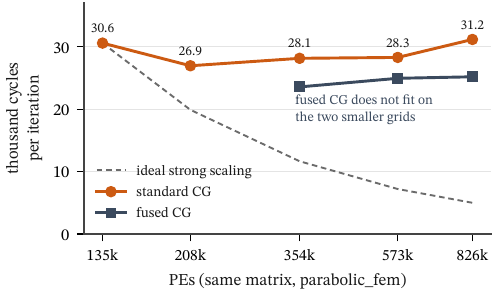}
  \caption{More PEs do not help \mat{parabolic_fem}: cycles per CG iteration for this matrix
    (525,825 rows) on 135k to 826k PEs, one slope per grid width; the smallest grid runs a
    different code image. Six times as many PEs give no speed-up; the dashed line is ideal strong
    scaling. Fused CG does not fit in PE memory on the two smallest grids.}
  \label{fig:strong-cg}
\end{figure}

\begin{figure}[t]
  \centering
  \includegraphics[width=\columnwidth]{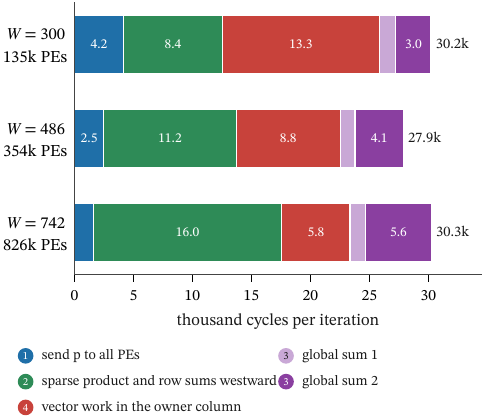}
  \caption{Where an iteration goes: cycles at the root owner for standard CG on \mat{parabolic_fem} at
    three grid widths (profiled build, one run each). Wider grids shrink the vector work per owner
    and the sending of $p$, and lengthen the product with its row-sum chain and the second
    allreduce; the totals differ by at most 2.4k cycles.}
  \label{fig:iteration}
\end{figure}

An iteration takes 45--54\,\textmu s of device time on the five large matrices, and about
31\,\textmu s of it does not depend on the matrix on this grid (device time divided by the inner
iterations). About three quarters of an iteration is the sparse product with its row-sum chain and the two
allreduces, and on \mat{parabolic_fem} six times as many PEs leave the iteration at 36--42\,\textmu s with standard CG. This section
takes one iteration apart, shows on that one matrix that more PEs do not shorten it, and measures
two levers on it: the two-level allreduce and fused CG\rev{ (one allreduce per iteration instead of two, Sec.~\ref{sec:design})}. Two further changes, a tree allreduce and
a different placement of the owners, are estimates only.

\subsection{One Iteration}

At the root owner, about half of an iteration of standard CG is the sparse product with the
row-sum chain (51--53\%), a fifth is the local vector work, i.e.\ the scalar products and vector
updates (19--23\%), and a fifth is waiting in the two allreduces (20--23\%). These are
profiles of \rev{the five matrices for which we have profiled builds (not the seven of Table~\ref{tab:matrices}), with} 0.53--0.94M rows on the full grid: \mat{parabolic_fem} (the $W=742$
bar of Fig.~\ref{fig:iteration}), \mat{audikw_1}, and three matrices distributed with the system
(0.73--0.74M rows): an HPCG-type 3D problem on a $90^3$ grid, a 2D Poisson problem on an $861^2$
grid and an image matrix, a symmetric $742{,}000\times742{,}000$ matrix with about 2.2 million
stored entries. The profile cannot separate the sparse
product from the row-sum chain. The allreduce share is an upper bound for the cost of the
allreduce itself, because it also contains waiting for owners that arrive late. In the second
allreduce the owners arrive together, and a single-word allreduce over the 1,113 owners costs
about 5.3--5.6k cycles (7.1--7.4\,\textmu s). The shares depend on the matrix and the grid: on
\mat{parabolic_fem} at $W=300$ the vector work is 44\% and the product with its chain and the
allreduces together 42\%.

On a fixed grid the cycles per iteration follow a linear model,
$T=22{,}991+41.5\,\text{nnz}_\text{max}+13.7\,K_y$, where $\text{nnz}_\text{max}$ is the number of
nonzeros of the busiest tile and $K_y$ the number of vector entries per owner. Fitted at one grid
size, it predicts four held-out shapes within \newg{2.6}\%\newg{, and four more shapes from refinement runs, not fitted, within 3.4\%}. Its constant, 22,991 cycles or
31\,\textmu s \newg{(95\% interval 21--41\,\textmu s, fitted on six shapes)}, is the part of an iteration that does not depend on the matrix on this grid. From
\mat{Fault_639} to \mat{audikw_1} the iteration grows from 34k to 40k cycles; in the model, half of that
comes from the busiest tile (+74 nonzeros, +3.1k cycles) and half from the longer vector piece per
owner (+274 entries, +3.8k cycles). More nonzeros cost little: with the same kernel, a generated
matrix with 43 million nonzeros takes 39,422 cycles per iteration and one with 480 million 58,190,
48\% more for 11 times the nonzeros\newg{ (56\% at the same $K_y$, which is 540 for the larger matrix and 854 for the smaller one)}. The model does not transfer to another grid width, where it
was off by 25\%\rev{; the next subsection therefore compares grid widths by measurement}.

\subsection{More PEs Did Not Help on \mat{parabolic_fem}}

On \mat{parabolic_fem}, 6.1 times as many PEs give no speed-up. Standard CG takes 30,577, 26,947,
28,140, 28,282 and 31,162 cycles per iteration on 135k, 208k, 354k, 573k and 826k PEs, i.e.\ 40.8,
35.9, 37.5, 37.7 and 41.5\,\textmu s (Fig.~\ref{fig:strong-cg}); the grids have width $W=300$--742
and height $H=3W/2$. The middle of the curve ($W=372$--618) is flat within 5\%, and both ends are
higher, by 13.5\% at $W=300$ and 15.6\% at $W=742$ relative to $W=372$. Against the smallest grid
the parallel efficiency of the largest is 16\%.

The profile at three widths shows how the costs move (Fig.~\ref{fig:iteration}). From $W=300$ to
742, the vector work at the root owner falls by 7.5k cycles, because each owner holds fewer
entries, and the sending of $p$ falls by 2.5k. The product with its row-sum chain grows by 7.6k
cycles and the second allreduce by 2.6k, about 3.9 cycles per row of the grid. The totals (30.2k,
27.9k and 30.3k cycles at $W=300$, 486 and 742) differ by at most 2.4k. Because $W$, $H$ and $K_y$
change together and there are three points, this describes the balance; it does not separate the
chain from the allreduce, and it does not separate the width from the height of the grid.

For \mat{parabolic_fem}, the time per iteration therefore does not fall with more PEs: the growth of the
chain and of the second allreduce offsets the shrinking vector work and sending of $p$. The evidence
is one matrix, one slope per grid width, and a grid whose width and height change together. Across matrices on the full grid the iteration grows
only by about a fifth from 29 to 78 million nonzeros, while a GPU iteration grows with the number of
nonzeros; this is consistent with Sec.~\ref{sec:tts}, seen from the wafer.

\subsection{Levers and Their Ceilings}

Two levers are measured. The one that mattered is already in the design. With a one-level allreduce,
in which the sum runs through all 1,113 owners in one chain, standard CG on \mat{parabolic_fem} at
$W=742$ takes 51.5--52.0k cycles per iteration instead of 30.6--31.2k (two build pairs). The
two-level allreduce saves about 20.8k cycles per iteration and makes an iteration 1.67--1.68 times
faster. The two builds differ only in the allreduce code. The segment length matters little: 17, 33
and 67 owners give 31,529, 31,162 and 31,321 cycles.

Fused CG saves 11--19\% of the cycles per iteration in runs of fixed length: 18.7--19.2\% on
\mat{parabolic_fem} (two build pairs) and 10.9--11.1\% on the three matrices distributed with the system.
At the root owner it removes the second allreduce (5,556 cycles on \mat{parabolic_fem}). The vector work
falls by 0.44k cycles on \mat{parabolic_fem} but grows by up to 1.9k on the three matrices distributed with the system, which
offsets part of that saving: the net saving is 5.7k cycles on \mat{parabolic_fem} and 3.5--3.6k on the
others. In refinement on \mat{Fault_639} fused
CG needed 2--5\% more inner iterations, and the solve time still fell by 11\% (Sec.~\ref{sec:tts}).
By the memory rule of Sec.~\ref{sec:design}, it does not link on the two smallest grids of
Fig.~\ref{fig:strong-cg} (at $W=372$ it needs 8,942\,B and \chg{only} 8,908\,B are free).\revdel{ Predicted by the rule, not built: it fits poisson2d\_1m and the four matrices of 0.91--0.95M rows, with 1.4--3.8\,KB of free memory to spare.}

Better allreduces cannot give much more. In no profile did the root owner wait more than 23\% of an
iteration in the allreduces, so an allreduce of zero cost would make an iteration at most
$1/(1 - 0.23)\approx1.30$ times faster. Two further changes are outlook, not measurements. Tree-based
schedules reach up to 1.63$\times$ over fixed-pattern schedules in a cycle-accurate
simulator~\cite{Pasqualoni2026}; applied to our allreduce time, that would save about 9\% per
iteration, if the simulator figure transfers to the hardware and to our two-level chain. Fusion and
a tree are not additive, because fusion already removes one of the two allreduces. A third untested
change is a lower cost per hop: at each hop of the chain the compute engine of an owner receives the
running sum, adds its own value and sends it on, and the routers do not forward it alone. Any such gain is
bounded by the same 1.3$\times$. The second outlook item, the owner placement, would move the
owners from the western edge to a middle column, which halves the longest row-sum chain; from the
profile we estimate 15--20\% less time per iteration, untested.

For the break-even such per-iteration savings weigh less than setup. On \mat{Fault_639} against the A100, an allreduce
of zero cost would move the break-even from 117 to about 101 solves, and removing the FP64 residual
of the worker altogether to 106; a program load of 10\,s instead of 81\,s would move it to 47. The
worker moves the break-even less than a free allreduce on all five large matrices. On the wafer at
most a further 1.3 times is left in the allreduce; for the break-even, setup matters more.
Section~\ref{sec:limits} states the answer and the limits.

\section{Limits and Conclusion}\label{sec:limits}

\chg{A wafer-scale chip that keeps the matrix on chip pays off for a complete solver when the matrix has tens of millions of nonzeros (our five are structural-mechanics problems) and is solved many times. On 29--78 million nonzeros one solve is 1.2--4.3 times faster than on the four GPUs (Sec.~\ref{sec:tts}), and with the setup of both machines counted the wafer is ahead after 5--551 solves, depending on the GPU and the matrix (Sec.~\ref{sec:bill}). On matrices with a few million nonzeros there is no clear advantage: the wafer is never ahead of the MI300A, the H100 or the H200, and ahead of the A100 only on \mat{poisson2d_1m}, after 1,220 solves. The price is 98--198\,s of setup per matrix. A compile of about 20 minutes\revdel{ (16--20 observed)} comes once per matrix shape and is reused when only the values change; it follows the shared service and its queue, so we do not count it. For FP64 accuracy the wafer also needs 1.2--2.9 times the iterations of the GPUs\revdel{ (1.5--1.6 on the two small ones)}, and its FP64 residual on the worker takes 6--29\% of a solve.}

\chg{These results rest on the following limits. \new{The GPUs reach as far as the H200; we did not measure a Blackwell GPU.} We used one wafer generation and one software release at 750\,MHz, one CS-3 at a time on several systems over the campaign, with an untuned wafer side: one inner tolerance per matrix, chosen once, and a last refinement step that overshoots. We compare Jacobi-scaled CG on the five large matrices and unscaled CG on the two small ones, not the best solver per machine, and a GPU user who solves many times with one matrix can amortise a stronger preconditioner or a sparse factorisation, so this limit matters most where the wafer wins\newg{; we also solved one right-hand side at a time on every machine}.}

\chg{We compare time, not energy; from nameplate power alone, a CS-3 system at up to 27\,kW~\cite{Cerebras2026} against an A100 board at about 0.4\,kW~\cite{NVIDIA2024} and an MI300A socket at about 0.55\,kW~\cite{AMD2025}, a solve on the five large matrices would cost the wafer roughly 16--31 times the energy of the A100\new{, 14--27 times that of the H100 and 17--31 times that of the H200 (power limit 700\,W each, as the driver reports it)} and 17--\new{34} times that of the MI300A. The estimate compares a whole system with a board or socket, uses maximum rather than drawn power, and leaves out the CPUs and the setup. The wafer holds many nonzeros but few rows: its row limit \newg{in our implementation} is about 1.4 million rows, every matrix compared here has at most one million, and the complete solver ran to $10^{-10}$ only up to 78 million nonzeros. The iteration-time result rests on one matrix for the PE count and on profiles of five matrices for the shares. The break-even points are estimates from measured setup and solve times; what they leave out is listed in Sec.~\ref{sec:bill}.}

Per iteration, little is left to gain. The two-level allreduce, already part of the design, made an
iteration 1.67 times faster than a one-level sum; fusing the two allreduces into one saves a
further 11--19\% of the cycles; and an allreduce of zero cost would give at most 1.3 times.
Tree schedules, a lower cost per hop and a middle owner column stay untested
(Sec.~\ref{sec:why}).
\newg{What remains is partly a matter of the PE. FP64 accuracy costs a trip to the worker in every refinement step;
emulating FP64 on the wafer, as has been shown for dense matrix products~\cite{KattiSastry2026}, might remove that
trip, the 6--29\% worker share and the 2--7\% transfers, but would raise the cost per iteration and per nonzero; we did not test \rev{it}. The row limit of about 1.4 million rows is a property of our implementation, not of the wafer: it follows from the 48\,KiB per PE and from keeping the vectors on one column of owners, so larger problems would need more memory per PE or another placement. Six times as many PEs did not shorten an iteration of
\mat{parabolic_fem}, so more PEs alone are unlikely to help.}
The largest lever \newg{we found} is the setup: the program load alone is 78--91\,s per matrix, and on
\mat{Fault_639} a load of 10\,s instead of 81\,s would move the break-even against the A100 from
117 to 47 solves, where a free allreduce would move it only to 101.

\paperack
\setlength{\bibitemsep}{1pt plus 1pt}
\printbibliography[heading=bibintoc,title={References}]

\end{document}